\documentclass[12pt,a4paper]{article}
\usepackage[a4paper,left=15.5mm,right=15.5mm,top=20mm,bottom=20mm,footskip=9mm]{geometry}
\usepackage[OT1]{fontenc}
\usepackage[british]{babel}
\usepackage[protrusion=true,expansion=false]{microtype}

\usepackage{amsmath,amssymb,graphicx,booktabs,array,longtable,tabularx,multirow}
\usepackage[super,sort&compress]{natbib}
\setcitestyle{super,comma}

\usepackage{setspace,caption,placeins}
\usepackage{xr}
\IfFileExists{Supplementary_Information.aux}{%
  \externaldocument[supp-]{Supplementary_Information}%
}{%
  \newlabel{supp-note:1}{{1}{2}{}{}{}}%
  \newlabel{supp-fig:validation}{{1}{5}{}{}{}}%
  \newlabel{supp-tab:models}{{1}{3}{}{}{}}%
  \newlabel{supp-tab:training}{{2}{3}{}{}{}}%
  \newlabel{supp-note:7}{{7}{26}{}{}{}}%
  \newlabel{supp-tab:discoveries}{{8}{13}{}{}{}}%
  \newlabel{supp-tab:physical}{{6}{10}{}{}{}}%
  \newlabel{supp-fig:physical_distributions}{{2}{11}{}{}{}}%
  \newlabel{supp-tab:physical_thresholds}{{7}{12}{}{}{}}%
  \newlabel{supp-note:3}{{3}{12}{}{}{}}%
  \newlabel{supp-tab:novelty_origin}{{9}{14}{}{}{}}%
  \newlabel{supp-tab:orbits}{{10}{15}{}{}{}}%
  \newlabel{supp-tab:tolerance}{{11}{15}{}{}{}}%
  \newlabel{supp-fig:budget}{{5}{25}{}{}{}}%
  \newlabel{supp-tab:budget_counts}{{18}{25}{}{}{}}%
  \newlabel{supp-fig:exploration}{{3}{16}{}{}{}}%
  \newlabel{supp-note:4}{{4}{16}{}{}{}}%
  \newlabel{supp-tab:hillrobust}{{12}{17}{}{}{}}%
  \newlabel{supp-tab:synthesis_groups}{{13}{18}{}{}{}}%
  \newlabel{supp-tab:synthesis_strata}{{15}{20}{}{}{}}%
  \newlabel{supp-tab:sensitivity}{{17}{23}{}{}{}}%
  \newlabel{supp-tab:class_size_support}{{14}{19}{}{}{}}%
  \newlabel{supp-note:5}{{5}{18}{}{}{}}%
  \newlabel{supp-note:6}{{6}{21}{}{}{}}%
  \newlabel{supp-tab:stage_times}{{16}{21}{}{}{}}%
  \newlabel{supp-tab:traditional_time}{{19}{27}{}{}{}}%
  \newlabel{supp-fig:productivity}{{4}{24}{}{}{}}%
  \newlabel{supp-note:2}{{2}{6}{}{}{}}%
  \newlabel{supp-tab:stablepass}{{3}{6}{}{}{}}%
  \newlabel{supp-tab:representationaudit}{{5}{9}{}{}{}}%
}
\usepackage[hidelinks,unicode]{hyperref}
\hypersetup{pdftitle={CrystalGenBench: benchmarking crystal generative models for physically viable prototype discovery},pdfauthor={Ke-Xin Pang; Ze-Feng Gao; Zhong-Yi Lu; Yan Gao}}
\DeclareCaptionFont{figurecaption}{\fontsize{9}{10.8}\selectfont}
\DeclareCaptionFont{frameworkcaption}{\fontsize{9}{9.7}\selectfont}
\renewcommand{\arraystretch}{1.15}

\renewcommand{\figurename}{Fig.}

\newenvironment{displaywithreference}
  {\par\noindent\begin{minipage}{\linewidth}\setlength{\parskip}{5pt}}
  {\end{minipage}\par}
\begin{document}
\renewcommand{\figurename}{Fig.}
{\raggedright\setstretch{1.03}\setlength{\parindent}{0pt}
\noindent{\Large\bfseries CrystalGenBench: benchmarking crystal generative models for physically viable prototype discovery\par}
\vspace{4pt}
Ke-Xin Pang$^{1,*}$, Ze-Feng Gao$^{2,3,*,+}$, Zhong-Yi Lu$^{2,3,+}$, and Yan Gao$^{1,\dagger}$\par
\vspace{3pt}
{\small
$^{1}$State Key Laboratory of Metastable Materials Science and Technology and Hebei Key Laboratory of Microstructural Material Physics, School of Science, Yanshan University, Qinhuangdao 066004, China\par
$^{2}$School of Physics and Key Laboratory of Quantum State Construction and Manipulation (Ministry of Education), Renmin University of China, Beijing 100872, China\par
$^{3}$AI-Driven Quantum Materials Research Center, School of Physics, Renmin University of China, Beijing 100872, China\par
}}
\insert\footins{%
  \vbox{%
    \hsize=\textwidth
    \setstretch{1}\fontsize{10}{12}\selectfont
    \raggedright\setlength{\parindent}{0pt}\setlength{\parskip}{1pt}%
    $^{*}$\,These authors contributed equally to this work.\par
    $^{+}$\,Co-corresponding authors.\par
    \href{mailto:zfgao@ruc.edu.cn}{zfgao@ruc.edu.cn} (Ze-Feng Gao) and \href{mailto:zlu@ruc.edu.cn}{zlu@ruc.edu.cn} (Zhong-Yi Lu).\par
    $^{\dagger}$\,Corresponding author. \href{mailto:yangao9419@ysu.edu.cn}{yangao9419@ysu.edu.cn} (Yan Gao).\par
  }%
}
\vspace{1pt}
\begingroup\setstretch{1.07}\section*{Abstract}\spaceskip=.30em plus .15em minus .10em
Crystal generative models hold the potential to expand materials space, yet their overall capacity to translate plausible sampling into effective materials discovery remains unclear. Here we introduce CrystalGenBench, integrating yield, efficiency, predicted synthesizability, innovation and diversity (YESID) under unified energetic, harmonic-phonon and structural-matching protocols. \mbox{Twelve representative models} spanning major generative paradigms are trained from scratch on 1.16 million Crystoria structures screened for thermodynamic and dynamical viability and evaluated alongside a conventional substitution--relaxation method. Physical and structural evaluation reveals fivefold differences in distinct new prototype counts at comparable material yields, while the highest innovation ratio coincides with limited diversity. Among learned-model discoveries, materials with new prototypes receive favourable structure-based synthesis predictions less frequently than those with known prototypes (25.3\% versus 37.9\%). Because downstream evaluation dominates runtime, integrating exploration breadth, predicted synthesis support and complete generation and evaluation time reveals more than 40-fold variation in discovery productivity, with the leading model achieving approximately ten times that of conventional substitution. CrystalGenBench pinpoints paradigm-specific bottlenecks, guiding the development of next-generation crystal generative models.
\par\endgroup
\section*{Introduction}
\begingroup\setstretch{0.895}\setlength{\parskip}{3pt}\spaceskip=.30em plus .15em minus .10em
The discovery of new crystalline materials underpins advances in fundamental science and technological innovation~\cite{jansen2018,cheetham2024}. Yet the vast combinatorial space of chemical compositions and periodic atomic arrangements poses a formidable challenge to conventional materials discovery strategies~\cite{hautier2011ionic,pickard2011airss}. Large-scale materials databases, high-throughput calculations and machine learning have substantially expanded the reach of computational materials exploration~\cite{jain2013materialsproject,merchant2023gnome}. More recently, generative artificial intelligence has opened a new route to materials design by learning the coupled distributions of chemistry and periodic geometry and directly proposing crystal structures~\cite{cdvae,mattergen,debreuck2025review}. Beyond accelerating candidate screening, these models promise to expand accessible materials space beyond known structural templates. Fulfilling that promise requires moving beyond generating statistically plausible unit cells to delivering physically viable, structurally novel and experimentally relevant materials.\par\vfill\newpage

Remarkable progress has been made in developing crystal generative models capable of navigating complex chemical and structural spaces. Variational autoencoders and equivariant diffusion models have established effective approaches for learning periodic atomic arrangements~\cite{cdvae,mattergen,diffcsp}, while flow-based methods such as FlowMM\cite{flowmm}, stochastic interpolants and diffusion transformers have expanded the range of generative mechanisms and offered routes to improved sampling efficiency~\cite{crystalflow,omatg,crystaldit,crystalite}. Explicit crystallographic representations, Bayesian flow networks and autoregressive language models further exploit complementary parameterizations of crystal space~\cite{crystalformer,symmcd,symmbfn,crystallm}. Accompanying these methodological advances, evaluation has progressively shifted from structural validity and distributional fidelity towards discovery-oriented criteria. MatterGen\cite{mattergen} demonstrates the utility of stable, unique and novel (SUN) materials as a measure of generative success, while Matbench Discovery establishes task-oriented evaluation principles for thermodynamic stability screening~\cite{riebesell2025matbench}. LeMat-GenBench further standardizes multidimensional evaluation across crystal generators~\cite{lemat}, and PhononBench underscores the importance of lattice dynamics in assessing physical viability~\cite{phononbench}. Comparisons with conventional substitution strategies reveal distinct strengths in discovering new compounds and structural frameworks~\cite{baselines}, whereas reinforcement learning offers a route to guiding exploration towards underrepresented regions of materials space~\cite{park2026reinforcement}. Meanwhile, structure-based synthesizability prediction~\cite{pucgcnn,wrensys} and quality-adjusted generation rates~\cite{mal2026diffcrysgen} extend discovery-oriented assessment towards experimental relevance and computational productivity. Collectively, these developments lay the groundwork for evaluating crystal generative models as instruments of materials discovery. However, comparing checkpoints pretrained on heterogeneous databases with varying physical curation confounds architectural design with training-set coverage.

Translating generated candidates into genuine structural discovery also exposes coupled evaluation challenges across material identity, experimental relevance and computational cost. Because a new composition can instantiate a familiar structural prototype~\cite{baselines,mehl2017aflow}---and composition-conditioned structure predictors likewise exhibit prototype dependence~\cite{prototype_dependence}---material-level discovery counts conflate chemical substitution with the emergence of distinct periodic geometries. Moreover, multiple chemical realizations of a new prototype can differ substantially in predicted synthesis support, meaning that the unit used to count structural innovation and the unit used to assess experimental promise must be linked explicitly. Even prolific prototype discovery can concentrate within a narrow subset of elements or crystallographic symmetries~\cite{park2026reinforcement}, while experimental realization remains governed by kinetic pathways and synthesis conditions beyond static energetic and harmonic stability~\cite{metastability,szymanski2023alab,synthassessment}. In addition, evaluating true discovery productivity requires accounting for structural relaxation, physical qualification and novelty matching after generation~\cite{lemat}, as generative paradigms ranging from explicit symmetry-constrained samplers to unconstrained geometric diffusion and autoregressive text models may trade off physical fidelity, geometric novelty and computational overhead in fundamentally different ways. How effectively distinct generative paradigms convert raw sampling into nonredundant, synthesis-supported new prototypes while maintaining broad chemical and crystallographic exploration therefore remains unresolved.

Here we introduce CrystalGenBench, a controlled, discovery-oriented benchmark evaluating twelve representative crystal generative models spanning major generative paradigms alongside a conventional training-composition substitution (TCS) control. All learned models are trained from scratch on a common 1.16-million-structure training partition drawn from the Crystoria dataset~\cite{crystoria} screened jointly for thermodynamic and dynamical viability, and are assessed within a unified yield--\allowbreak{}efficiency--\allowbreak{}synthesizability--\allowbreak{}innovation--\allowbreak{}diversity (YESID) framework under common interatomic-potential relaxation, competing-phase hull, harmonic-phonon and structural-matching protocols. Distinguishing weak novelty (new chemistries on training-observed prototypes) from strong novelty (unmatched periodic geometries) reveals that comparable material yields conceal fivefold differences in distinct new prototype counts, while high innovation ratios do not guarantee broad chemical or crystallographic exploration. Beyond structural innovation, we find that materials with new prototypes receive favourable synthesis predictions less frequently than those with known prototypes (25.3\% versus 37.9\% across learned-model discoveries). Integrating these discovery outcomes with complete generation and evaluation time reveals more than 40-fold variation in discovery productivity, with the leading generative model achieving approximately ten times that of conventional substitution. Together, these findings resolve paradigm-specific bottlenecks in generative crystal discovery and provide quantitative guidance for developing next-generation crystal generative models.

\par\spaceskip=0pt\setstretch{0.95}
\begin{displaywithreference}
\section*{Results}
\vspace{-9pt}
\subsection*{CrystalGenBench framework}
\small\setstretch{0.89}\setlength{\parskip}{2pt}\spaceskip=.29em plus .14em minus .10em
CrystalGenBench evaluates twelve representative models with a common training population and discovery protocol (Fig.~\ref{fig:framework}). We excluded 62,052 Crystoria structures covering 21,845 compositions across the TopoClass reference set~\cite{topoclassdata} and the near-hull evaluation set. The common dataset comprises 1,288,374 structures spanning 76 elements and 1--48 primitive atomic sites, partitioned into 1,159,713 training, 64,162 validation and 64,499 test structures (Fig.~\ref{fig:framework}a). The twelve learned generators\cite{cdvae,mattergen,diffcsp,flowmm,crystalflow,omatg,crystaldit,crystalite,crystalformer,symmcd,symmbfn,crystallm}---spanning variational autoencoders, equivariant and symmetry-preserving diffusion, flow matching, stochastic interpolants, diffusion transformers, Bayesian flow networks and autoregressive language models---are trained from scratch under a common validation-based stopping rule (Supplementary Note~\ref*{supp-note:1}, Supplementary Fig.~\ref*{supp-fig:validation} and Supplementary Tables~\ref*{supp-tab:models} and \ref*{supp-tab:training}). As a nonlearned baseline, the TCS control recombines parent geometries and compatible donor compositions from the same training set prior to local relaxation (Supplementary Note~\ref*{supp-note:7}). Shared training membership provides every learned generator with an identical empirical reference while preserving each model's native parameterization, objective and sampling mechanism, whereas TCS probes nonlearned geometric recombination under the exact same information and request budget.
\par\vspace{2pt}
\spaceskip=0pt{\centering\setstretch{1}\captionsetup{type=figure,font=frameworkcaption,skip=2pt}
\includegraphics[width=\linewidth,trim=0bp 4bp 0bp 3.5bp,clip]{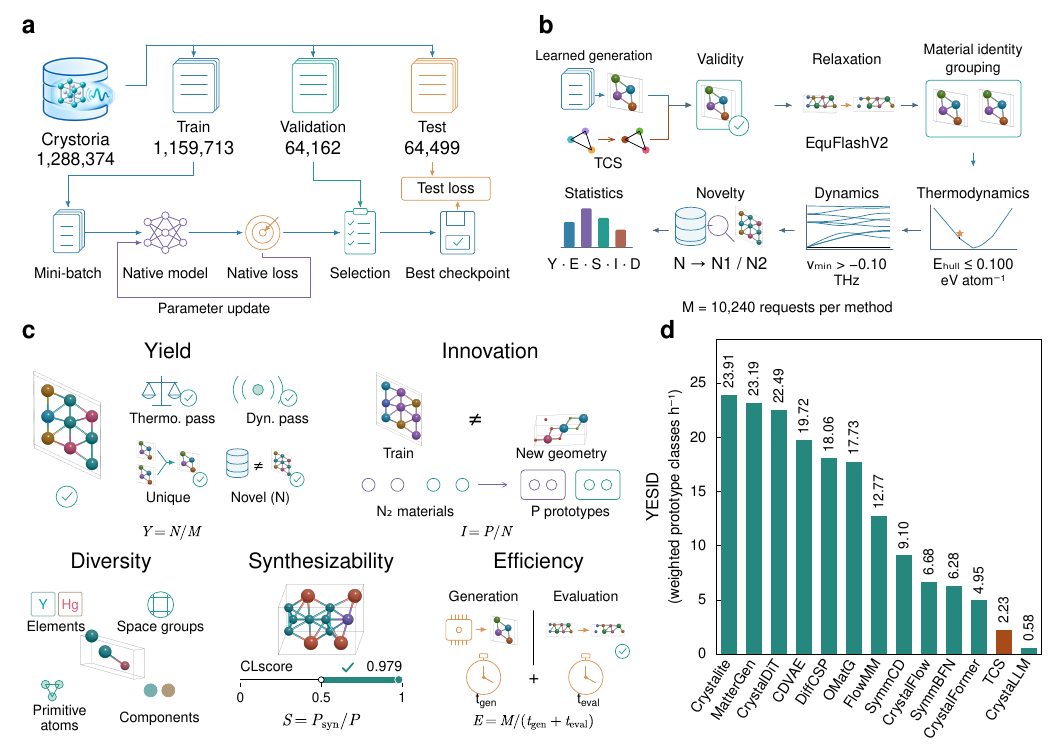}
\caption{\textbf{Overview of CrystalGenBench and the YESID framework.} \textbf{a}, Common dataset and model training workflow. Twelve representative crystal generative models are trained from scratch on the same Crystoria training set, with checkpoint selection based on validation loss and subsequent evaluation on the held-out test set. \textbf{b}, Crystal generation and evaluation workflow, including structural validity, relaxation, material identity grouping, thermodynamic and dynamical qualification, training-relative novelty and downstream assessment. Identity grouping preserves individual members; a class is counted only if an actual member satisfies all required criteria. Twelve trained models and the nonlearned training-composition substitution (TCS) branch each supply $M=10{,}240$ raw requests to the same evaluation workflow; TCS draws training parents and donor compositions without model fitting. \textbf{c}, Five complementary evaluation dimensions. Yield ($Y=N/M$) measures qualified new-material discovery; innovation ($I=P/N$) measures distinct new prototypes per discovered material; diversity ($D$) characterizes chemical and crystallographic exploration breadth across all $N$ materials; synthesizability ($S=P_{\mathrm{syn}}/P$) measures the fraction of new prototype classes with predicted synthesis support; and efficiency ($E=M/t$) measures end-to-end request throughput, where $t=t_{\mathrm{gen}}+t_{\mathrm{eval}}$. The innovation diagram groups strongly novel materials into distinct prototype classes. The teal segment of the CLscore scale marks scores $>0.5$, and the filled point shows the score of Er$_4$Zn$_7$Re. A new prototype contributes once to $P_{\mathrm{syn}}$ if at least one sampled realization exceeds the threshold. The innovation grouping is conceptual. All displayed crystal structures are actual evaluated examples. \textbf{d}, Integrated discovery productivity ($YESID=DP_{\mathrm{syn}}/t$) of thirteen methods, ranked in descending order. TCS is shown in burnt orange throughout the main figures. All methods use common stage-specific computational resources, with materials and prototypes counted independently within each method.}\label{fig:framework}
\par}
\end{displaywithreference}

\pagebreak
\setstretch{1.25}
Each method contributes $M=10{,}240$ raw requests to the same evaluation workflow (Fig.~\ref{fig:framework}b). The twelve learned models contribute 122,880 requests, with TCS contributing a separate 10,240. Valid candidates undergo atomic and cell relaxation using EquFlashV2~\cite{equflash}. We screen relaxed structures for energy above a fixed competing-phase hull ($E_{\mathrm{hull}}\leq100$ meV per atom) and minimum harmonic phonon frequency~\cite{phonopy} ($\nu_{\min}>-0.10$ THz). Species-aware structural matching~\cite{pymatgen} groups material identities and assesses novelty against the complete training set. An identity contributes once when an actual member meets both physical criteria and material novelty. Failed requests remain in $M$. Materials and prototypes are counted independently within each method. Pooled learned-model statistics combine the twelve model-specific discovery sets, while overall rankings also include TCS.

The framework distinguishes five discovery capabilities (Fig.~\ref{fig:framework}c). Yield $Y=N/M$ measures the number $N$ of qualified, distinct new materials per raw request. Anonymous structural matching partitions these materials into weak novelty, $\mathcal N_1$, and strong novelty, $\mathcal N_2$, according to whether a compatible training prototype matches. Thus, $N=n_1+n_2$, where $n_j=|\mathcal N_j|$. Grouping strongly novel materials by anonymous match gives $P$ distinct new prototype classes, and innovation measures this nonredundant output per discovered material, $I=P/N$. Diversity $D$ measures chemical and crystallographic exploration across all $N$ discoveries as the geometric mean of four normalized Hill effective category counts~\cite{hill}:

\begin{equation}\label{eq:diversity}
D=\left(
\frac{B_{\mathrm{elem}}}{76}
\frac{B_{\mathrm{SG}}}{230}
\frac{B_{\mathrm{atom}}}{48}
\frac{B_{\mathrm{comp}}}{48}
\right)^{1/4},
\end{equation}

The four counts quantify the breadth and evenness of element identities, space groups, primitive-cell sizes and numbers of constituent elements. To estimate synthesis support, we apply a pretrained structure-based predictor~\cite{pucgcnn,wrensys}. A new prototype contributes to $P_{\mathrm{syn}}$ if at least one sampled strongly novel realization obtains a crystal-likeness score (CLscore) greater than 0.5. Synthesizability $S=P_{\mathrm{syn}}/P$ is the fraction of such supported prototypes. Efficiency $E=M/t$ counts processed requests per active hour, where $t$ includes generation and downstream evaluation, with shared reference construction and training excluded. The corresponding discovery rates are

\begin{equation}\label{eq:discovery_rates}
YE=\frac{N}{t},\qquad
YIE=\frac{P}{t},\qquad
\mathrm{YESID}=Y\times E\times S\times I\times D
=\frac{DP_{\mathrm{syn}}}{t}.
\end{equation}

Here $YE$ counts new materials per hour and $YIE$ counts distinct new prototypes per hour. YESID weights the rate of discovering synthesis-supported new prototypes by diversity across the complete qualified material set. Thus a method can have high yield or synthesis support yet have low integrated productivity if it discovers few distinct prototypes within the measured time.

Applying the YESID framework reveals more than 40-fold variation in discovery productivity across the thirteen methods (Fig.~\ref{fig:framework}d). The model with the highest end-to-end request throughput achieves the lowest integrated discovery productivity. These contrasting performances highlight the distinct discovery capabilities captured by the individual YESID dimensions.

\endgroup

\begin{displaywithreference}
\subsection*{Yield}
\setstretch{1.05}
Across 122,880 requests, the twelve learned models discover 31,145 qualified new materials, counted independently within each model (Fig.~\ref{fig:yield}a). MatterGen has the highest material discovery yield (35.96\%), followed by DiffCSP\cite{diffcsp} (33.13\%), CrystalDiT\cite{crystaldit} (31.74\%), Crystalite\cite{crystalite} (30.74\%) and SymmCD\cite{symmcd} (30.33\%). Yields reach 11.95\% for CrystalFlow\cite{crystalflow} and 10.45\% for CrystaLLM\cite{crystallm}. TCS discovers 1,356 qualified materials ($Y=13.24\%$), ranking eleventh under the same request budget (Supplementary Table~\ref*{supp-tab:discoveries}). The spread in yield reflects both the number of structures that pass physical qualification and the number of distinct new materials that remain after accounting for identity and training novelty.
\par\vspace{4pt}
{\centering\setstretch{1}\captionsetup{type=figure,font=figurecaption,skip=4pt}
\includegraphics[width=\linewidth,trim=0bp 9bp 0bp 10bp,clip]{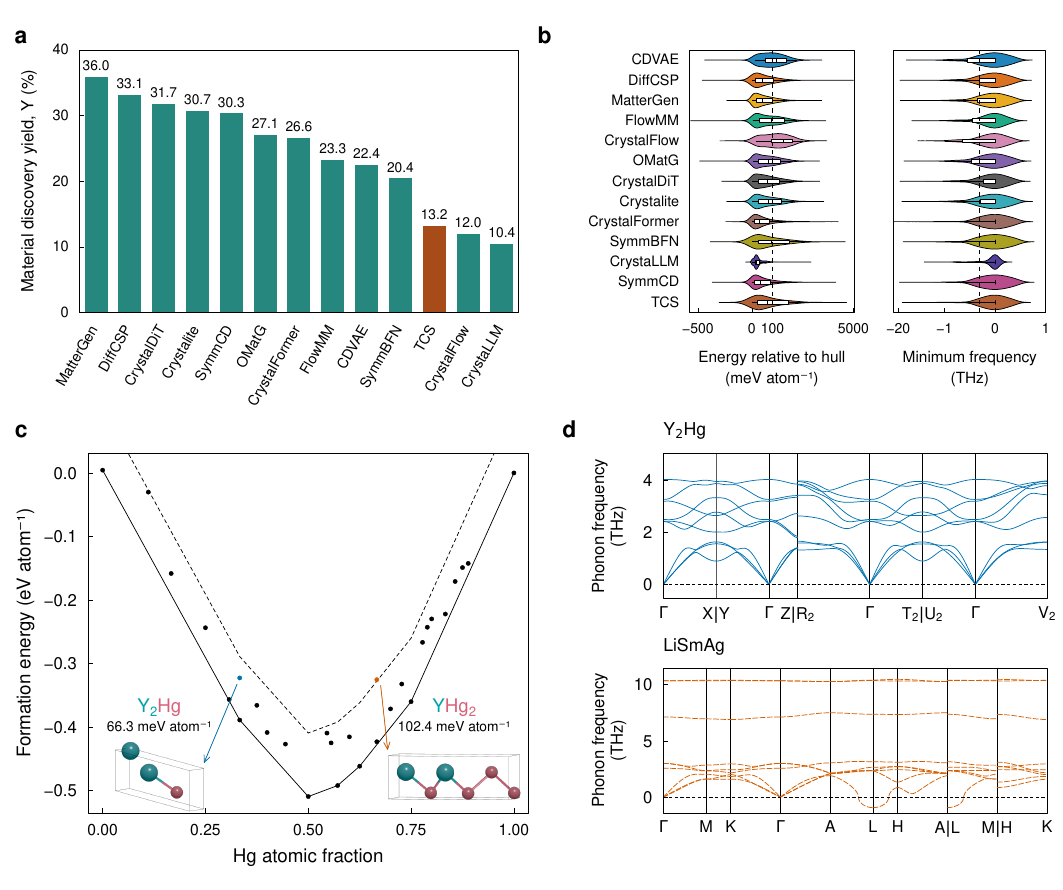}
\caption{\textbf{Physical qualification and material discovery yield.} \textbf{a}, Material discovery yield ($Y=N/M$), ranked in descending order, where $N$ is the number of physically qualified, distinct new materials and $M=10{,}240$ is the number of raw generation requests per method. Burnt orange identifies TCS. \textbf{b}, Distributions of signed energies relative to the fixed reference hull ($\Delta E_{\mathrm{hull}}$) for converged structures and minimum phonon frequencies ($\nu_{\min}$) for thermodynamically qualified structures with completed phonon calculations. Negative $\Delta E_{\mathrm{hull}}$ values indicate energies below the fixed reference hull, with $E_{\mathrm{hull}}=\max(0,\Delta E_{\mathrm{hull}})$. Violins represent kernel density estimates scaled to equal maximum thickness. Boxes indicate the interquartile range, central ticks denote the median and horizontal lines span the 5th--95th percentiles. Symmetric-logarithmic axes retain the full distributions. Dashed lines indicate the qualification thresholds of 100 meV atom$^{-1}$ and $-0.10$ THz, respectively. \textbf{c}, Fixed convex hull of the Y--Hg binary system (solid line), reference phases (black points) and the 100 meV atom$^{-1}$ admission window (dashed line). Y$_2$Hg (blue filled circle) and YHg$_2$ (orange filled circle) lie on opposite sides of the thermodynamic qualification threshold. Insets show their relaxed crystal structures. \textbf{d}, Phonon dispersions of dynamically qualified Y$_2$Hg (blue solid lines) and unqualified LiSmAg (orange dashed lines). Black dashed lines indicate zero frequency. A vertical bar in a wavevector label separates distinct endpoints that share the same horizontal coordinate. The plotted branches stop and restart at each such break. Dynamical qualification is determined using a shifted $12\times12\times12$ reciprocal-space mesh supplemented by the exact $\Gamma$ point. Sample sizes are provided in Supplementary Table~\ref*{supp-tab:physical} and Source Data; the TCS distributions contain 9,027 hull energies and 5,129 completed phonon evaluations.}\label{fig:yield}
\par}
\end{displaywithreference}

\begingroup\setstretch{1.50}\setlength{\parskip}{8pt}\parfillskip=0pt plus .78\linewidth\spaceskip=.365em plus .135em minus .075em
Thermodynamic qualification probes energetic competitiveness against reference phases~\cite{riebesell2025matbench,lemat}. Dynamical qualification probes harmonic stability against collective displacements~\cite{phononbench,phonopy,phonopytheory}. Of the 72,176 thermodynamically qualified learned-model requests, 56,540 also meet the dynamical criterion and 21.66\% fail it. Retention ranges from 65.65\% for CrystalFlow to 88.94\% for CrystalFormer\cite{crystalformer}. For TCS, 4,423 of 5,129 thermodynamically qualified requests also qualify dynamically (86.24\%, Supplementary Table~\ref*{supp-tab:physical}). The distributions in Fig.~\ref{fig:yield}b expose differences in both the energy and frequency ranges explored by the methods. The signed hull distance retains candidates whose predicted formation energy is below the fixed reference envelope. It is distinct from the nonnegative energy above hull used in qualification. Minimum frequencies are reported for thermodynamically qualified structures. All 72,176 such learned-model requests have finite phonon results, so their conditional retention reflects the dynamical threshold. Supplementary Fig.~\ref*{supp-fig:physical_distributions} shows the full linear-coordinate distributions for the twelve learned models, with sample sizes and qualification counts in Supplementary Table~\ref*{supp-tab:physical}.

Representative crystals illustrate the two screens. Y$_2$Hg and YHg$_2$ lie 66.3 and 102.4 meV per atom above the fixed Y--Hg hull, respectively, on opposite sides of the thermodynamic admission threshold (Fig.~\ref{fig:yield}c). The 100 meV per atom window allows near-hull, potentially metastable candidates~\cite{metastability}. Y$_2$Hg also passes the dynamical criterion, whereas LiSmAg exhibits pronounced imaginary phonon modes (Fig.~\ref{fig:yield}d). Qualification therefore uses both phase competition and lattice dynamics on the same relaxed geometry.

The highest physical qualification count does not translate into the highest discovery yield. CrystaLLM produces the largest numbers of thermodynamically and jointly qualified requests (10,119 and 8,393), yet contributes only 1,070 distinct new materials. MatterGen obtains 3,682 distinct new materials from a smaller pool of 5,581 jointly qualified requests, achieving 3.44 times the material discovery yield of CrystaLLM (Supplementary Tables~\ref*{supp-tab:discoveries} and \ref*{supp-tab:physical}). This reversal shows how redundancy and training novelty can dominate the conversion of physically qualified candidates into discoveries.

The discovery population is more sensitive to the thermodynamic admission window than to the tested frequency tolerances. Tightening the minimum-frequency threshold from $-0.10$ to $-0.01$ THz retains 96.45\% of qualified learned-model material identities, whereas reducing the hull cutoff from 100 to 50 meV per atom retains 63.89\%. Supplementary Table~\ref*{supp-tab:physical_thresholds} reports the full threshold comparisons. They assess material discovery yield after reselecting the qualified representatives and preserve the primary population for the prototype and productivity analyses.\par\endgroup

\begin{displaywithreference}
\setstretch{1.05}
\subsection*{Innovation}
Comparable material yield can conceal large differences in the scale of structural discovery (Fig.~\ref{fig:innovation}a). CDVAE\cite{cdvae} discovers 2,298 qualified new materials and 1,383 distinct new prototypes, whereas CrystalFormer discovers 2,726 materials and 272 prototypes. Although CrystalFormer discovers more materials, CDVAE discovers 5.08 times as many new prototypes. This separation matters because material-level novelty includes both new chemical realizations of familiar prototypes and new periodic atomic arrangements~\cite{baselines,mehl2017aflow}. The innovation ratio therefore measures the conversion of material discoveries into distinct new geometries, alongside the absolute number of new prototypes. Many physically qualified chemical realizations can contribute to yield while belonging to training-observed geometries. Among materials with training-unmatched geometries, repeated realization of the same prototype further reduces the count of independent structural discoveries.
\par\vspace{4pt}
{\centering\setstretch{1}\captionsetup{type=figure,font=figurecaption,skip=4pt}
\includegraphics[width=\linewidth]{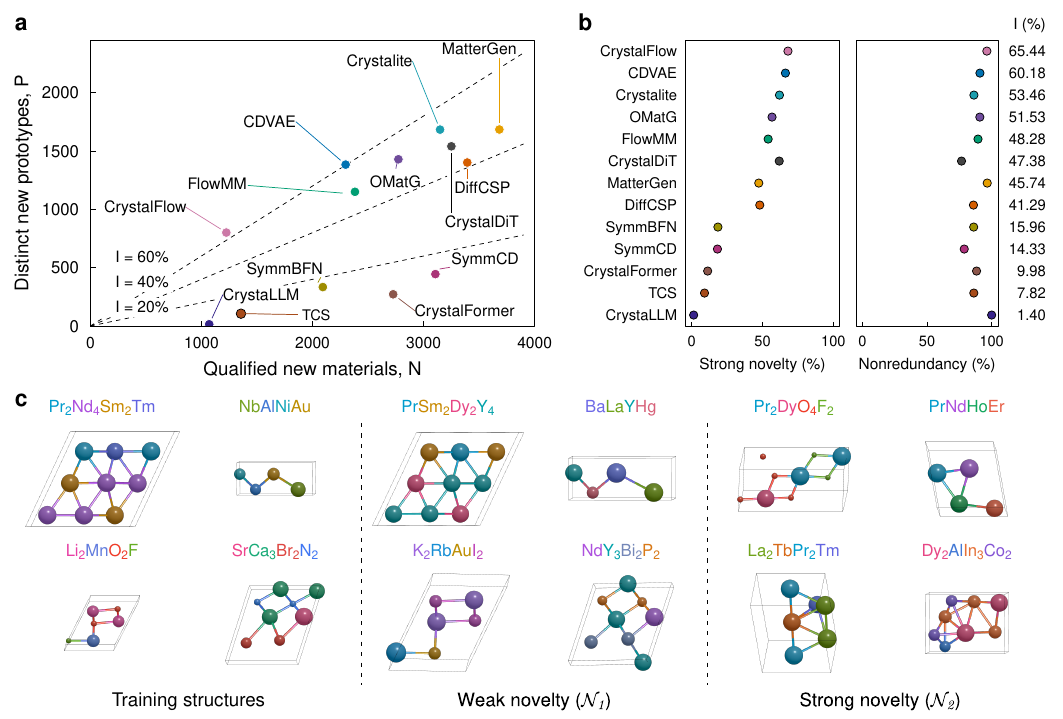}
\caption{\textbf{Nonredundant structural innovation.} \textbf{a}, Number of distinct new prototypes ($P$) versus the number of qualified new materials ($N$) for twelve learned generators and TCS (burnt orange). Dashed lines indicate constant innovation ratios ($I=P/N$) of 20\%, 40\% and 60\%. \textbf{b}, Decomposition of innovation into the strong novelty fraction ($n_2/N$) and prototype nonredundancy ($P/n_2$), with methods ranked by decreasing $I$. The right-hand column reports the corresponding innovation ratios. \textbf{c}, Four corresponding sets of training structures (left), weakly novel materials ($\mathcal{N}_1$, middle) and strongly novel materials ($\mathcal{N}_2$, right). Structures at the same relative position in the three groups have matched anonymous stoichiometries and atom counts and are shown at the same scale. Weakly novel materials retain known structural prototypes, whereas strongly novel materials exhibit no anonymous geometric match to any compatible structure in the training set. Atomic colours correspond to the chemical formula labels, sphere radii scale with covalent radii~\cite{cordero} and connections are determined using CrystalNN. Structural matching and visualization details are provided in Supplementary Note~\ref*{supp-note:3}.}\label{fig:innovation}
\par}
\end{displaywithreference}

The innovation ratio ranges from 1.40\% for CrystaLLM to 65.44\% for CrystalFlow. To identify the origins of these disparities, we decompose innovation into two complementary factors (Fig.~\ref{fig:innovation}b):

\begin{equation}\label{eq:innovation_decomposition}
I=\frac{P}{N}=\frac{n_2}{N}\frac{P}{n_2},
\end{equation}

\begingroup\setstretch{1.36}
where $n_2/N$ measures the strong novelty fraction and $P/n_2$ quantifies prototype nonredundancy among strongly novel materials. CDVAE and CrystalFormer exhibit similar prototype nonredundancy (90.93\% and 88.31\%), but markedly different strong novelty fractions (66.19\% and 11.30\%), indicating that their disparity in innovation arises predominantly from the exploration of new structural geometries. Conversely, although Crystalite discovers more strongly novel materials than MatterGen (1,951 versus 1,744), its lower prototype nonredundancy (86.26\% versus 96.56\%) results in nearly identical prototype counts. CrystalFlow combines the highest strong novelty fraction with high prototype nonredundancy, whereas CrystaLLM achieves complete nonredundancy among only 15 strongly novel materials. These contrasting results distinguish two bottlenecks in structural innovation: discovering materials with new geometries and avoiding redundant discoveries within the resulting prototype space (Supplementary Table~\ref*{supp-tab:discoveries}).

The structures in Fig.~\ref{fig:innovation}c show how chemical substitution and geometric novelty are separated. BaLaYHg retains the prototype of training-set NbAlNiAu despite their different chemical identities. PrNdHoEr shares the same four-atom ABCD stoichiometry, yet has no anonymous geometric match in the compatible training references. The four displayed triplets hold anonymous stoichiometry and atom count constant to make geometric differences directly comparable. Anonymous matching permits species reassignment while preserving stoichiometry and periodic geometry~\cite{pymatgen}. Strong novelty is assessed against the complete compatible reference for each material. The distinction is consequential when no training material has a compatible anonymous stoichiometry and cell count. A nonempty compatible set permits a direct negative geometric test. Evaluating innovation within that subset checks whether the separation between models depends primarily on gaps in training stoichiometry and cell size. Of 12,137 new prototype classes across the twelve learned models, 10,882 (89.66\%) include members with nonempty compatible training references. CDVAE still yields 4.21 times as many classes as CrystalFormer within this subset (1,100 versus 261). Supplementary Table~\ref*{supp-tab:novelty_origin} separates the material and prototype counts by reference availability.

A new geometry can also belong to a familiar symmetry family. For OMatG\cite{omatg}, 1,125 of 1,573 strongly novel materials (71.52\%) occupy Wyckoff-orbit families present in the training set (Supplementary Table~\ref*{supp-tab:orbits}). The matching-tolerance analysis quantifies the dependence of these geometric classifications on the adopted criteria (Supplementary Table~\ref*{supp-tab:tolerance}). Thus strong novelty identifies a training-relative geometric difference that does not require a new crystallographic family. This distinction also explains why structures of the same crystallographic family can be separated at the prototype level. Symmetry records equivalence of sites, whereas the anonymous tests compare the arrangement of the periodic structures under the chosen tolerances.

The TCS control establishes that new geometries can emerge through elemental substitution and local relaxation. Every initial TCS structure has an exact anonymous match to its training parent, yet relaxation yields 123 strongly novel materials and 106 distinct new prototype classes ($I=7.82\%$). Eleven learned models exceed this prototype output, including when their counts are restricted to the nonempty-reference subset. MatterGen and Crystalite each discover approximately 15.9 times as many distinct new prototypes as TCS under the same raw request budget (Supplementary Note~\ref*{supp-note:7} and Supplementary Tables~\ref*{supp-tab:discoveries} and \ref*{supp-tab:novelty_origin}). The advantage of the leading learned generators therefore lies in the scale of nonredundant prototype discovery achieved under a fixed request budget.

Prototype discovery remains active throughout the evaluated sampling range, with a net increase of 2,327 model-specific prototype classes over the final 2,048 requests per learned model (Supplementary Fig.~\ref*{supp-fig:budget} and Supplementary Table~\ref*{supp-tab:budget_counts}).\par\endgroup

\begin{displaywithreference}
\subsection*{Diversity}
Discovery of distinct prototypes measures structural innovation, while diversity assesses how discoveries populate chemical and crystallographic space~\cite{lemat,park2026reinforcement}. Across all qualified new materials, including both novelty classes, aggregate diversity ranges from 0.14472 for CrystaLLM to 0.21374 for SymmCD (Table~\ref{tab:diversity}). CrystalFlow has the highest innovation ratio but the second-lowest diversity (0.16990). SymmCD and CrystalFormer combine relatively low innovation ratios with broad exploration. TCS achieves diversity comparable to Crystalite (0.18965 versus 0.19186), despite their markedly different prototype outputs. A high innovation ratio can coexist with a concentrated chemical or crystallographic distribution.
\par\smallskip
{\centering\setstretch{1}\captionsetup{type=table}\small
\caption{\textbf{Chemical and crystallographic diversity of qualified new materials.}}\label{tab:diversity}
\par\noindent\begin{minipage}{\textwidth}\footnotesize Diversity is evaluated across all $N$ qualified new materials, including both weakly and strongly novel materials. $B_{\mathrm{elem}}$, $B_{\mathrm{SG}}$, $B_{\mathrm{atom}}$ and $B_{\mathrm{comp}}$ denote the Hill order-one effective category counts of elements, space groups, primitive-cell atom counts and numbers of constituent elements, respectively. The aggregate diversity $D$ is calculated as the geometric mean of these effective counts normalized by their fixed category-domain sizes of 76, 230, 48 and 48, respectively. Bold values indicate the largest observed value in each diversity column across the twelve learned models and the conventional substitution--relaxation method.\end{minipage}\par\vspace{5pt}\centering
\setlength{\tabcolsep}{6pt}\renewcommand{\arraystretch}{1.24}
\begin{tabular}{lrrrrrr}\toprule
& & \multicolumn{4}{c}{Effective category counts} & \\\cmidrule(lr){3-6}
Method & $N$ & $B_{\rm elem}$ & $B_{\rm SG}$ & $B_{\rm atom}$ & $B_{\rm comp}$ & $D$\\\midrule
CDVAE & 2,298 & 47.88 & 24.31 & 12.61 & 4.30 & 0.19900\\
DiffCSP & 3,393 & 50.39 & 28.90 & 13.90 & 3.87 & 0.21006\\
MatterGen & 3,682 & 56.41 & 27.91 & 14.40 & 2.87 & 0.20044\\
FlowMM & 2,382 & 46.90 & 20.80 & 12.14 & 2.85 & 0.17009\\
CrystalFlow & 1,224 & 41.37 & 14.84 & 12.49 & 4.38 & 0.16990\\
OMatG & 2,773 & 51.81 & 19.73 & 13.92 & 2.61 & 0.17429\\
CrystalDiT & 3,250 & 45.76 & 22.08 & 12.23 & \textbf{4.98} & 0.19774\\
Crystalite & 3,148 & 46.69 & 22.91 & 12.59 & 4.05 & 0.19186\\
CrystalFormer & 2,726 & \textbf{58.59} & \textbf{31.37} & \textbf{14.62} & 2.92 & 0.21014\\
SymmBFN & 2,093 & 48.87 & 27.35 & 12.61 & 2.87 & 0.18614\\
CrystaLLM & 1,070 & 31.27 & 25.75 & 8.30 & 2.64 & 0.14472\\
SymmCD & 3,106 & 56.57 & 31.11 & 14.31 & 3.34 & \textbf{0.21374}\\
\midrule
TCS & 1,356 & 49.87 & 28.34 & 13.33 & 2.77 & 0.18965\\
\bottomrule\end{tabular}
\par}
\end{displaywithreference}

\pagebreak[4]
\begingroup\setstretch{1.50}\setlength{\parskip}{8pt}\parfillskip=0pt plus .78\linewidth\spaceskip=.365em plus .135em minus .075em\setlength{\abovedisplayskip}{18pt}\setlength{\belowdisplayskip}{18pt}\setlength{\abovedisplayshortskip}{12pt}\setlength{\belowdisplayshortskip}{14pt}
For each descriptor $x$, Hill order-one diversity is the effective number of categories~\cite{hill}:

\begin{equation}\label{eq:hill_entropy}
B_x=\exp\left[-\sum_c p_x(c)\ln p_x(c)\right],
\end{equation}

Here $p_x(c)$ is the normalized weight of category $c$. Each material contributes equal total elemental weight, shared among its constituent elements. Other descriptors count materials directly. CrystalFormer leads in effective counts of elements, space groups and primitive-cell sizes, while CrystalDiT leads in diversity of the number of constituent elements. SymmCD leads on the aggregate measure through breadth across the four attributes (Table~\ref{tab:diversity}). The effective counts distinguish frequent categories from those represented by very few discoveries. A frequently generated chemistry can populate many prototype classes yet give a concentrated elemental distribution. Conversely, chemical substitution can occupy a broad elemental range without producing many new geometries. The complementary distributions place both types of exploration on the same discovery cohort.

The distributions reveal exploration preferences beyond the rankings. Lanthanides account for 55.54\% of elemental weight for CrystaLLM and 32.63\% for MatterGen. Space group No.~8 ($Cm$) accounts for 23.98\% of OMatG discoveries, compared with 0.24--0.61\% for SymmBFN\cite{symmbfn}, CrystalFormer and SymmCD. The latter three models instead place 17.94--19.30\% of their discoveries in space group No.~12 ($C2/m$; Supplementary Fig.~\ref*{supp-fig:exploration}a). For compositional complexity, 36.80\% of CrystalDiT discoveries contain at least five elements, compared with 0.65\% for OMatG. Yet only 5.05\% of CrystalDiT discoveries contain more than 16 atoms per primitive cell, compared with 10.90\% for CrystalFormer (Supplementary Fig.~\ref*{supp-fig:exploration}b). Chemical complexity and primitive-cell size capture different aspects of materials exploration.

Matched-count subsampling at 1,070 discoveries per model broadly preserves differences in exploration breadth. Replacing Hill order one with order two gives a Spearman rank correlation of 0.951, and alternative aggregation weights yield correlations of 0.783--1.000 (Supplementary Note~\ref*{supp-note:4} and Supplementary Table~\ref*{supp-tab:hillrobust}). The broad differences therefore persist across sample-count and metric choices, while the ordering of closely performing models is more sensitive. Diversity measures breadth among the observed discoveries, and its variations help distinguish broad exploration from repeated discoveries in a narrow region of the common domain.\par\endgroup

\begin{displaywithreference}
\subsection*{Synthesizability}
\setstretch{1.05}
Physical qualification provides evidence of energetic competitiveness and harmonic stability, while synthesis also depends on reaction pathways and conditions~\cite{metastability,szymanski2023alab,synthassessment}. We use the pretrained 100-member positive--unlabelled crystal graph convolutional neural network (PU-CGCNN)~\cite{cgcnn,pucgcnn} ensemble released with WrenSys~\cite{wrensys}. A mean CLscore~\cite{pucgcnn} greater than 0.5 identifies 10,068 prediction-passing materials among the 31,145 qualified new materials discovered by the twelve learned models (32.33\%; Fig.~\ref{fig:synthesis}a). The predicted pass fraction ranges from 16.92\% for CrystaLLM to 40.10\% for CrystalFormer. CrystalFlow, the model with the highest innovation ratio, has a predicted pass fraction of 21.49\%. For TCS, 377 of 1,356 qualified materials pass (27.80\%). These values describe predictions for assessed structures under a fixed predictor and threshold.
\par\vspace{4pt}
{\centering\setstretch{1}\captionsetup{type=figure,font=figurecaption,skip=4pt}
\includegraphics[width=\linewidth,trim=0bp 10bp 0bp 7bp,clip]{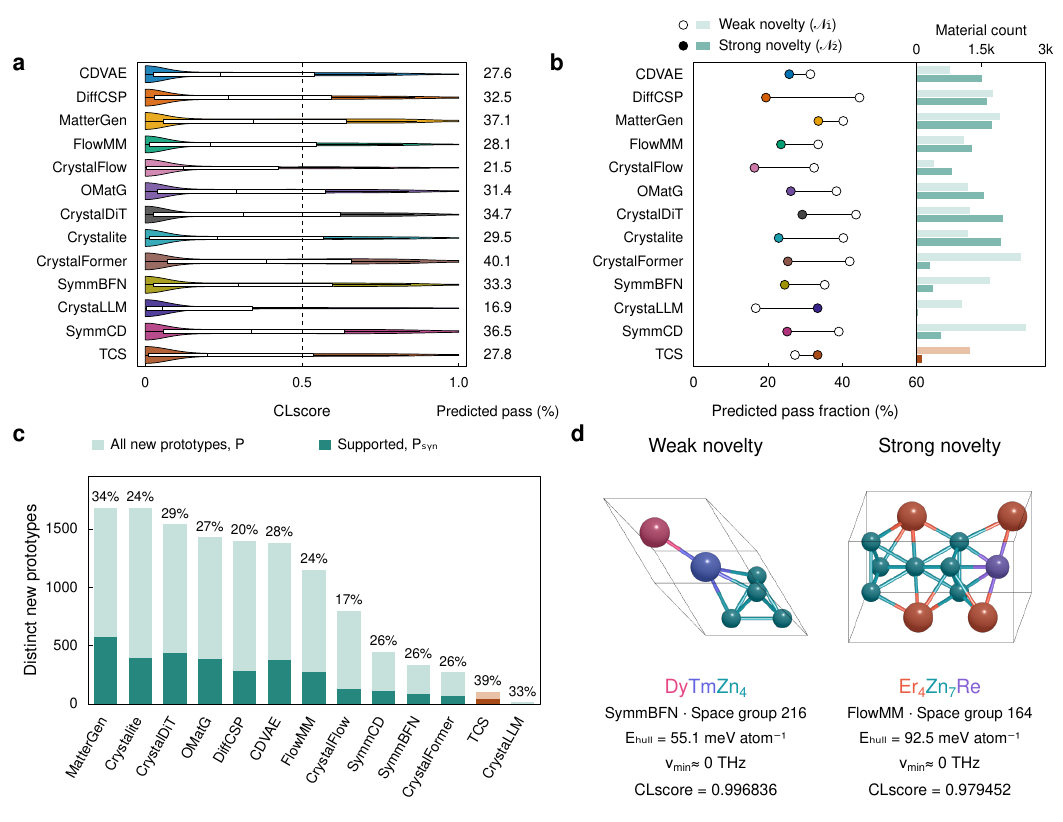}
\caption{\textbf{Predicted synthesizability of crystal discoveries.} \textbf{a}, Distributions of CLscores for all $N$ qualified new materials from each of thirteen methods, obtained by averaging predictions from the pretrained ensemble of 100 positive--unlabelled crystal graph convolutional neural networks (PU-CGCNNs). The dashed line indicates the prediction threshold of 0.5, and the right-hand column reports the fraction of materials satisfying CLscore $>0.5$. Violins represent kernel density estimates scaled to equal maximum thickness. Boxes indicate the interquartile range, central ticks denote the median and horizontal lines span the 5th--95th percentiles. \textbf{b}, Predicted synthesis pass fractions for weakly novel materials ($\mathcal{N}_1$, open circles) and strongly novel materials ($\mathcal{N}_2$, filled circles). Pale and dark horizontal bars on the right indicate the corresponding material counts $n_1$ and $n_2$, respectively, using the separate upper axis. \textbf{c}, Numbers of distinct new prototypes ($P$, light bars) and their synthesis-supported subset ($P_{\mathrm{syn}}$, dark bars), ranked by decreasing $P$. Percentages indicate synthesizability ($S=P_{\mathrm{syn}}/P$). A supported prototype contains at least one strongly novel material satisfying CLscore $>0.5$, with prototype membership independent of the scores and held fixed across thresholds. \textbf{d}, Representative weakly and strongly novel materials, DyTmZn$_4$ and Er$_4$Zn$_7$Re, respectively. The corresponding generative models, space groups, energies above hull, minimum phonon frequencies and CLscores are indicated. The displayed decimal places record the numerical outputs of the ensemble. Frequencies with absolute magnitudes below $10^{-6}$ THz are displayed as approximately zero. Crystal structures are shown at matched physical scales. Sample sizes are provided in Supplementary Table~\ref*{supp-tab:synthesis_groups} and Source Data; TCS contributes 1,356 materials (1,233 weakly and 123 strongly novel). Burnt orange identifies TCS.}\label{fig:synthesis}
\par}
\end{displaywithreference}

\begingroup\setstretch{1.115}
Among learned-model discoveries, 6,573 of 17,322 weakly novel materials and 3,495 of 13,823 strongly novel materials pass the synthesis screen, giving 37.95\% and 25.28\%, respectively. The difference is 12.66 percentage points based on the unrounded fractions. Strongly novel materials have lower pass fractions in eleven of the twelve models (Fig.~\ref{fig:synthesis}b and Supplementary Table~\ref*{supp-tab:synthesis_groups}). For DiffCSP, the fractions are 44.61\% for weak novelty and 19.44\% for strong novelty. CrystaLLM is the exception, with only 15 strongly novel materials, five of which pass. The TCS control shows a different pattern, with 27.25\% of weakly novel and 33.33\% of strongly novel materials passing. The lower predicted synthesis pass fraction for strongly novel materials therefore describes the pooled learned-model discoveries.

Differences in chemistry and structural complexity may contribute to this association, alongside the experimental-data prior of the predictor~\cite{pucgcnn,synthassessment}. Within comparable strata covering 15,992 discoveries from eleven learned models, pass fractions weighted by overlap within each model and averaged equally across models are higher for weak than strong novelty (36.06\% versus 20.74\%). The same pattern holds within these strata at thresholds of 0.4 and 0.6 (Supplementary Table~\ref*{supp-tab:synthesis_strata}). These observational estimates quantify conditional associations between structural novelty and predicted synthesizability within the shared strata.

Prototype-level support links predicted synthesizability to nonredundant structural innovation. A prototype has predicted support if at least one sampled realization passes. Class membership is determined independently of the predictions. Across the twelve model-specific discovery sets, 3,153 of 12,137 new prototypes are supported (25.98\%; Fig.~\ref{fig:synthesis}c). CrystalFormer produces 72 supported prototypes despite leading in material-level pass fraction. MatterGen and Crystalite have almost identical new prototype output (1,684 and 1,683), yet MatterGen obtains more supported prototypes (575 versus 396, or 34.14\% versus 23.53\%). This difference persists at alternative thresholds (Supplementary Table~\ref*{supp-tab:sensitivity}). TCS has the highest support fraction among all thirteen methods (38.68\%), with 41 supported classes. CrystalFlow has the lowest prototype support fraction (16.60\%) despite its leading innovation ratio. The material and prototype comparisons therefore answer complementary questions about favourable individual predictions and the discovery of structurally distinct candidates with at least one favourable realization. The number of supported prototypes depends both on the fraction passing and on the size of the novel prototype population.

Class multiplicity can affect a support fraction because a class with more sampled realizations has more opportunities to pass. Of the 12,137 learned-model prototypes, 11,279 (92.93\%) have one sampled realization. Among these singleton classes, MatterGen still exceeds Crystalite in predicted support (554/1,635 or 33.88\% versus 329/1,538 or 21.39\%; Supplementary Table~\ref*{supp-tab:class_size_support}). The contrast cannot be explained solely by classes with more sampled realizations.

Individual high-scoring discoveries show that strong novelty can coexist with predicted synthesis support. DyTmZn$_4$ from SymmBFN and Er$_4$Zn$_7$Re from FlowMM illustrate weak and strong novelty, respectively (Fig.~\ref{fig:synthesis}d). DyTmZn$_4$ lies 55.13 meV per atom above the hull, has a minimum frequency near zero and receives CLscore 0.996836. Er$_4$Zn$_7$Re lies 92.45 meV per atom above the hull, has a minimum frequency near zero and receives CLscore 0.979452. It has no anonymous geometric match among 2,033 compatible training structures (Supplementary Note~\ref*{supp-note:5}). Both examples satisfy the common energetic and dynamical screening criteria. The reported decimal places identify the archived ensemble outputs for these particular structures. The scores prioritize candidates for further investigation, with experimental realization requiring separate evidence.\par\endgroup

\begin{displaywithreference}
\subsection*{Efficiency}
\setstretch{1.05}
For each method, the total active wall-clock time provides a common denominator for request throughput and the corresponding discovery rates (Table~\ref{tab:rates}). Evaluation takes longer than generation for every learned model, accounting for 57.0--99.5\% of measured time (Supplementary Note~\ref*{supp-note:6} and Supplementary Table~\ref*{supp-tab:stage_times}). Crystalite takes about 0.02 h to generate its candidates and 3.18 h to complete generation and evaluation. Accelerating sampling~\cite{flowmm,crystalite,mal2026diffcrysgen} can therefore have limited impact on discovery time when downstream evaluation~\cite{lemat} dominates. The computational comparison uses a fixed raw-request denominator. Methods with many qualified candidates may incur more downstream work, so evaluation cost is part of the measured discovery outcome. The stage-resolved totals allow the short sampling time of a generator to be distinguished from the resources required to establish its discoveries.
\par\smallskip
{\centering\setstretch{1}\captionsetup{type=table}\footnotesize
\caption{\textbf{End-to-end discovery performance of learned generators and the conventional substitution--relaxation method.}}\label{tab:rates}
\setlength{\tabcolsep}{3.0pt}\renewcommand{\arraystretch}{1.06}
\par\noindent\begin{minipage}{\textwidth}\footnotesize Each method receives 10,240 raw generation requests under common stage-specific computational resource allocations. Generation time ($t_{\mathrm{gen}}$) and evaluation time ($t_{\mathrm{eval}}$) constitute the total active wall-clock time ($t$). Evaluation includes structural relaxation, physical qualification, material identity and novelty matching, prototype counting, diversity assessment, synthesis prediction, prototype--score association and the sensitivity checks included in the primary timed protocol. Model training, held-out test evaluation, shared reference construction, pauses and queues are excluded. $E$, $YE$, $YIE$, $P_{\mathrm{syn}}/t$ and $YESID$ denote request throughput, material discovery rate, prototype discovery rate, synthesis-supported prototype discovery rate and diversity-adjusted synthesis-supported prototype discovery rate, respectively. Times are expressed in hours and rates in requests h$^{-1}$, materials h$^{-1}$, prototype classes h$^{-1}$ and diversity-weighted prototype classes h$^{-1}$, as appropriate. Bold values indicate the shortest time or highest rate across all thirteen methods in each column. The conventional substitution--relaxation method is listed below the learned models, and its total includes 22.90 min of executed failed-phonon work (Supplementary Note~\ref*{supp-note:7}). All rates are calculated from unrounded counts and times; later retrospective manuscript analyses are excluded.\end{minipage}\par\vspace{5pt}\centering
\begin{tabular}{lrrrrrrrr}\toprule
& \multicolumn{3}{c}{Computational time (h)} & \shortstack{Throughput\\(requests h$^{-1}$)} & \multicolumn{4}{c}{Discovery productivity (h$^{-1}$)}\\
\cmidrule(lr){2-4}\cmidrule(lr){5-5}\cmidrule(lr){6-9}
Method & $t_{\rm gen}$ & $t_{\rm eval}$ & $t$ & $E$ & $YE$ & $YIE$ & $P_{\rm syn}/t$ & YESID\\\midrule
CDVAE & 0.990 & 2.85 & 3.84 & 2663.4 & 597.7 & 359.7 & 99.1 & 19.72\\
DiffCSP & 0.161 & 3.14 & 3.30 & 3100.0 & 1027.2 & 424.1 & 86.0 & 18.06\\
MatterGen & 2.135 & 2.83 & 4.97 & 2060.9 & 741.0 & 338.9 & 115.7 & 23.19\\
FlowMM & 0.373 & 3.33 & 3.70 & 2765.2 & 643.2 & 310.5 & 75.1 & 12.77\\
CrystalFlow & 0.087 & 3.29 & 3.38 & 3029.3 & 362.1 & 237.0 & 39.3 & 6.68\\
OMatG & 0.231 & 3.58 & 3.81 & 2684.8 & 727.0 & 374.7 & 101.7 & 17.73\\
CrystalDiT & 0.110 & 3.75 & 3.86 & 2653.1 & 842.0 & 399.0 & 113.7 & 22.49\\
Crystalite & 0.016 & 3.16 & 3.18 & 3222.0 & 990.5 & \textbf{529.6} & \textbf{124.6} & \textbf{23.91}\\
CrystalFormer & 0.925 & 2.13 & 3.06 & 3349.1 & 891.6 & 89.0 & 23.5 & 4.95\\
SymmBFN & 0.039 & 2.51 & 2.55 & 4018.6 & 821.4 & 131.1 & 33.7 & 6.28\\
CrystaLLM & 0.095 & \textbf{1.16} & \textbf{1.26} & \textbf{8146.2} & 851.2 & 11.9 & 4.0 & 0.58\\
SymmCD & 0.303 & 2.42 & 2.73 & 3757.2 & \textbf{1139.6} & 163.3 & 42.6 & 9.10\\
\midrule
TCS & \textbf{0.004} & 3.49 & 3.49 & 2934.8 & 388.6 & 30.4 & 11.8 & 2.23\\
\bottomrule\end{tabular}
\par}
\end{displaywithreference}

\begingroup\setstretch{1.37}
CrystaLLM leads in end-to-end request throughput ($E=8{,}146.2$ requests per hour), SymmCD in qualified new-material discovery ($YE=1{,}139.6$ materials per hour), and Crystalite in nonredundant prototype discovery ($YIE=529.6$ classes per hour; Table~\ref{tab:rates}). Crystalite's prototype discovery rate is 44.4 times that of CrystaLLM despite processing fewer requests per hour. Request throughput reflects the time needed to process all outputs, whereas material and prototype discovery rates account for the fraction of those requests converted into new discoveries. The differing leaders show why faster sampling and higher raw throughput alone give little information about the expansion of structural space.

Including diversity and predicted synthesis support yields a more than 40-fold productivity range across the thirteen methods (Fig.~\ref{fig:framework}d). Crystalite, MatterGen and CrystalDiT lead with YESID values of 23.91, 23.19 and 22.49 diversity-weighted prototype classes per hour, respectively. CrystaLLM has the lowest value, 0.58. Crystalite combines a high innovation ratio with a short total time and achieves the largest synthesis-supported prototype discovery rate (124.6 classes per hour). MatterGen generates a larger number of supported prototypes (575 versus Crystalite's 396) through its high material yield and predicted support, offsetting a longer computation time. CrystalDiT combines high yield, innovation and predicted support with moderate total time. Similar discovery productivity thus arises from differing combinations of yield, innovation, breadth, support and cost. Crystalite makes more supported prototypes per hour while MatterGen produces more within the fixed request budget. These results illustrate the distinction between the size of a discovery set and the speed at which it is established. Because diversity is computed over all qualified materials, it adjusts the prototype rate for breadth across the whole discovered set.

TCS has the highest prototype-level predicted support fraction, with 41 supported new prototypes in 3.49 h, giving YESID 2.23. Its diversity is close to Crystalite's, and their request-processing rates are of the same order (2,934.8 and 3,222.0 requests per hour). Crystalite nevertheless achieves 10.7-fold higher productivity through a larger output of new materials and prototypes. Eleven learned models exceed TCS in both prototype output and YESID. The ranking therefore reflects the number of supported prototypes discovered at comparable breadth and the time required to discover them. This also explains why TCS can lead in prototype support fraction while occupying a much lower position in the YESID comparison. Excluding the recorded failed-phonon overhead raises TCS to 2.50 diversity-weighted classes per hour and leaves that comparison intact (Supplementary Note~\ref*{supp-note:7} and Supplementary Tables~\ref*{supp-tab:discoveries} and \ref*{supp-tab:traditional_time}).

Among the twelve learned models, rankings also respond to the discovery objective. Starting from the diversity-adjusted prototype discovery rate $YIDE=DP/t$, incorporating predicted synthesis support moves MatterGen from fifth to second and DiffCSP from second to fifth (Supplementary Fig.~\ref*{supp-fig:productivity} and Supplementary Table~\ref*{supp-tab:sensitivity}). Changing the score threshold to 0.4 or 0.6 preserves large productivity differences, while close rankings can change. At 0.6, MatterGen and Crystalite both score 18.11 at the reported precision. Among learned models, alternative descriptor weights give YESID Spearman correlations of 0.979--1.000, and Hill order two gives 1.000. Crystalite, MatterGen and CrystalDiT remain the leading three-model set across the tested diversity formulations (Supplementary Table~\ref*{supp-tab:hillrobust}). Effective structural discovery therefore depends on the rate of finding distinct new prototypes, the breadth of exploration and predicted synthesis support.\par\endgroup

\section*{Discussion}
CrystalGenBench shows that physically qualified new materials can differ substantially in their contribution to structural discovery. Yield, prototype innovation, exploration breadth and predicted synthesis support capture complementary capabilities beyond generation throughput. Elemental substitution and relaxation can also yield geometrically new prototypes, as the conventional control demonstrates. Leading learned generators discover distinct new prototypes at larger scales and attain substantially higher integrated discovery productivity under the common protocol. This comparison extends earlier studies of new compounds and structural frameworks~\cite{baselines,park2026reinforcement} by quantifying the scientific value and measured cost of the resulting discoveries.

The individual dimensions expose different targets for model development. Separating these capabilities helps connect improvements to the bottleneck they address. An increase in qualified candidate counts, for example, has a different implication when most candidates instantiate familiar geometries than when it yields additional independent structural discoveries. High physical qualification with limited prototype output suggests scope to explore beyond familiar geometries. High innovation with concentrated chemistry or symmetry suggests a need for broader exploration, for which property guidance and reinforcement learning provide possible routes~\cite{mattergen,park2026reinforcement}. Among the learned models, the association of strong novelty with lower predicted synthesis pass fractions persists within shared-support subsets. Synthesis-related signals could guide conditional exploration~\cite{pucgcnn,wrensys}, while a fixed synthesis predictor can favour distributions represented in its training data~\cite{synthassessment}. Because evaluation dominates cost in these runs, improvements to candidate generation and physical assessment should be judged together using the resulting discovery outputs~\cite{lemat,mal2026diffcrysgen}.

The comparisons depend on the study domain, screening protocol, generation budget and resources. The factors describe complementary outcomes on linked populations and are not statistically independent. Diversity describes the marginal distributions of qualified discoveries, and prototype support is defined for the actual chemical realizations sampled at the fixed budget. TCS is restricted to training-observed compositions, whereas learned generators can also explore new compositions within the common material domain. The measured advantage is relative to this specific conventional control. The common emitted-cell size restriction can interact with model-specific crystal representations. The shared EquFlashV2-based screen places the training selection and generated candidates on a consistent physical scale. Its accuracy, and that of finite-supercell phonons, varies across chemical systems. Differences in the chemical preferences of generators can therefore affect the comparison through the physical evaluator. The protocol does not resolve magnetic ground states or certify individual discoveries by first-principles calculations. Geometric novelty is relative to the training set and matching tolerances, so held-out or external structures can be rediscovered. The synthesis scores are not calibrated probabilities of experimental success~\cite{pucgcnn,wrensys,synthassessment}, and overlap with the predictor's training data cannot be excluded. The reported productivity characterizes post-training discovery rather than the full lifecycle cost of model development and deployment. Rankings are descriptive for one training and sampling realization per learned model, and sensitivity analyses quantify changes under the tested evaluation choices.

A natural extension is to define discovery objectives for materials with target properties while retaining checks on physical viability, prototype novelty, exploration breadth and synthesis support. Such evaluation requires property estimates appropriate to the target domain and sufficient evidence to distinguish improvements in proposal generation from improvements in discovery. Sequential use of higher-fidelity calculations, synthesis planning and experimental feedback could connect these benchmarks to closed-loop discovery~\cite{mattergen,szymanski2023alab}. The present comparison provides a basis for testing whether those advances increase the output of useful new prototypes per unit of computational effort.

\vspace{-15pt}\section*{Methods}\vspace{-4pt}
\begingroup\setstretch{0.97}
We trained each model once from random initialization on the same 1,159,713 Crystoria structures~\cite{crystoria}. Validation loss determined stopping and checkpoint selection. We evaluated each selected checkpoint once on the held-out test set. TCS paired training geometries with compatible training compositions. Each method received 10,240 requests, including failures, with no resampling (Supplementary Notes~\ref*{supp-note:1} and \ref*{supp-note:7}). For each valid proposal, we relaxed the cell and atomic positions using EquFlashV2~\cite{equflash} through the GGNN calculator~\cite{ggnn} and the FIRE optimizer~\cite{fire} in ASE~\cite{asefire}. We used a common energy correction~\cite{mpcorrection} and a fixed hull of 2,071,874 competing phases. A converged structure qualified if its energy above the hull was at most 100 meV per atom and its minimum harmonic phonon frequency exceeded $-0.10$ THz. We computed phonons by finite displacements with Phonopy~\cite{phonopy} in $2\times2\times2$ supercells built from translationally reduced cells~\cite{phonopymodule} and sampled frequencies on a shifted $12\times12\times12$ mesh~\cite{phonopysettings} supplemented by $\Gamma$ (Supplementary Note~\ref*{supp-note:2}). We used error bounds for symmetric eigenproblems~\cite{lapack} to assess near-zero modes across equivalent cells. Reference comparisons and numerical validation are reported in Supplementary Tables~\ref*{supp-tab:stablepass}--\ref*{supp-tab:representationaudit}.

Within each method, species-aware matching with pymatgen's StructureMatcher~\cite{pymatgen,pymatgenmatcher} grouped material identities and tested novelty against the training set. Materials with an anonymous training match were classified as weakly novel, whereas those with no match after a complete search of compatible training structures were classified as strongly novel. Connected components of the anonymous matching graph among strongly novel materials defined the distinct new prototype classes. We computed Hill diversity~\cite{hill} across all qualified new materials using elemental and crystallographic descriptors, with space groups and primitive cells assigned by spglib~\cite{spglib}. We scored the same representatives with the pretrained PU-CGCNN ensemble~\cite{pucgcnn,wrensys}. A new prototype counted once towards $P_{\mathrm{syn}}$ if any sampled realization had a mean CLscore above 0.5. We multiplied this count by diversity and divided by active generation and evaluation time under matched resources. Training, testing and shared reference construction were excluded. Rankings describe the observed runs. Supplementary Notes~\ref*{supp-note:3}--\ref*{supp-note:6} detail the matching rules, metric definitions, timing and sensitivity analyses.
\par\endgroup\vspace{-11pt}

\begingroup\setstretch{1.01}\urlstyle{same}\vspace{-6pt}\section*{Data availability}\vspace{-4pt}
The parent \href{https://github.com/KeXin-Pang/Crystoria}{Crystoria dataset} is described in Ref.~\citenum{crystoria} and can be downloaded from Hugging Face at \url{https://huggingface.co/datasets/kexinpang/Crystoria}. Model-level benchmark results, Crystoria split counts, aggregate dataset distributions and Source Data for all figures and tables (\href{https://github.com/KeXin-Pang/CrystalGenBench/releases/download/v0.1.0/CrystalGenBench_Source_Data.xlsx}{Excel} and~\href{https://github.com/KeXin-Pang/CrystalGenBench/releases/download/v0.1.0/CrystalGenBench_Source_Data.zip}{CSV}) are available at \url{https://github.com/KeXin-Pang/CrystalGenBench/releases/tag/v0.1.0}. Requests for candidate-level evaluation data can be directed to the corresponding authors.
\vspace{-12pt}\section*{Code availability}\vspace{-7pt}
\spaceskip=.30em plus .12em minus .11em\relax The evaluation and score-recomputation code (\href{https://github.com/KeXin-Pang/CrystalGenBench/releases/download/v0.1.0/CrystalGenBench_Code.zip}{\mbox{CrystalGenBench{\ttfamily\char95}Code.zip}}) is available under the Apache License 2.0 at \url{https://github.com/KeXin-Pang/CrystalGenBench/releases/tag/v0.1.0}. An interactive leaderboard provides access to the benchmark scores at \url{https://crstalbench.cn/#overview}.

\par\endgroup
\begingroup\small\raggedright\def\UrlFont{\fontsize{9}{10}\selectfont\ttfamily}\setstretch{1.055}\setlength{\bibsep}{4.2pt}\interlinepenalty=10000
\endgroup

\begingroup
\small
\setstretch{1.28}
\subsection*{Author contributions}
K.-X.P. performed the main calculations and drafted the manuscript. K.-X.P. and Y.G. conceived the study. Z.-F.G., Y.G., and Z.-Y.L. validated the results, supervised the research, and acquired funding. All authors discussed the results and revised the manuscript.

\subsection*{Funding}
This work was supported by the National Natural Science Foundation of China (Grant Nos. 12304202, 62476278, and 12434009), the Beijing Natural Science Foundation (Grant Nos. Z260002 and Z250005), the National Key R\&D Program of China (Grant No. 2024YFA1408601), the Hebei Natural Science Foundation (Grant No. A2023203007), and the Science Research Project of Hebei Education Department (Grant No. BJK2024085).

\subsection*{Competing interests}
The authors declare no competing interests.
\endgroup

\end{document}